\documentclass[11pt]{article}
\usepackage[a4paper,margin=1in]{geometry}
\usepackage{amsmath,amssymb,amsthm}
\usepackage{graphicx}
\usepackage[hidelinks]{hyperref}

\newtheorem{theorem}{Theorem}
\newtheorem{proposition}[theorem]{Proposition}
\newcommand{\items}{\mathcal{M}}
\newcommand{\agents}{\mathcal{N}}
\newcommand{\APS}{\operatorname{APS}}

\title{Approximate APS allocations for XOS valuations by maximizing price-margins}
\author{Uriel Feige\thanks{Weizmann Institute, Israel. uriel.feige@weizmann.ac.il}
\and Shaked Rashkovits\thanks{Weizmann Institute, Israel. shaked.rashkovits@weizmann.ac.il}}

\begin{document}
\maketitle

\begin{abstract}
We consider fair allocation of indivisible goods to agents with XOS valuations and arbitrary entitlements. We prove that there always exists an allocation that gives every agent at least a quarter of her anyprice share (APS), improving the previous guarantee of $1/6$. Our proof is by maximizing an objective function defined in terms of item prices and the minimum price of a set of items whose removal makes an agent's bundle unacceptable.
\end{abstract}

\section{Introduction}

Consider a set $\agents$ of agents and a set $\items$ of indivisible goods. Each agent $i\in\agents$ has an entitlement $b_i$ and an XOS valuation $v_i$ over $\items$. We study the AnyPrice share (APS), introduced by Babaioff, Ezra and Feige~\cite{BEF24} for agents with arbitrary entitlements. We show that there exists an allocation $A$ such that
\[
v_i(A_i)\geq \frac14\APS(\items,v_i,b_i)
\qquad\text{for every }i\in\agents.
\]

Our proof is quite simple. In one sentence, what it shows is that any allocation that maximizes ``price-margins" compared to $\rho$-APS is a $\rho$-APS allocation, when $\rho = \frac{1}{4}$. The notions of {\em permissible prices} and {\em margins} are defined in Section~\ref{sec:marginPotential}. Using these notions, our main theorem is the following.

\begin{theorem}\label{thm:quarter}
Consider an allocation instance with arbitrary entitlements and XOS valuations, and let $\rho = \frac{1}{4}$. Let $(A,p)$ be a pair consisting of a partial allocation and a permissible price function that maximizes the total margin $\mu(A,p)$. Then every agent receives an acceptable bundle.
\end{theorem}

{We believe that} {Theorem~\ref{thm:quarter} holds also for some constant $\rho>\frac14$.
However, the analysis of the stronger bound is currently considerably more involved than the one given here. Moreover, it falls short of determining the largest $\rho$ for which Theorem~\ref{thm:quarter} applies. In this paper we present only proofs that are simple and easy to follow, and hence we do not present the proofs for {lower} bounds stronger than $\frac{1}{4}$. Instead, we briefly discuss them in Section~\ref{sec:discussion}.}

The proof of Theorem~\ref{thm:quarter} modifies and puts together ingredients from earlier work described below.

\paragraph{From truncated welfare to margins.}
Ghodsi et al.~\cite{GHSY22} showed that when all agents have equal entitlements, there exists a $1/5$-MMS allocation for XOS valuations. Their proof first allocates any single item worth at least $1/5$ of an agent's maximin share (MMS) to that agent and removes both from the instance. In the residual instance, after normalizing the MMS values to one, they consider an allocation maximizing $\sum_i\min\{v_i(A_i),2/5\}$.

Feige and Grinberg~\cite{FG25} extend this approach to fractional APS partitions and obtain $1/6$-APS for arbitrary entitlements. The preliminary allocation of large items may decrease the APS of the remaining agents, so they handle such items within the allocation process. Assigning a large item can decrease the truncated welfare, and their proof analyzes cumulative changes over a sequence of allocations.

We introduce item prices, with the price of each agent's bundle bounded by her entitlement. An agent's \emph{margin} is the minimum price of items whose removal would make her bundle unacceptable. An unacceptable bundle has margin zero. If the prices on her remaining items are kept unchanged, the decrease in her margin is at most the price of the items taken from her. Hence, giving an agent with zero margin a bundle whose new margin exceeds its current price increases the total margin. We show that such an improvement is possible whenever an agent has value less than $1/4$ of her APS, including when she acquires a single large item. This implies that allocations (coupled with an appropriate choice of item prices) that maximize the sum of margins give each agent at least $\frac{1}{4}$-APS.

To our knowledge, the use of our particular objective function, one that simultaneously selects allocations and item prices and maximizes the price of the margins, is new. However, ingredients of it appear in earlier work that considered subadditive valuations.
Li and Sun~\cite{LS26} also use a potential that vanishes below the target, which is a function of bundle values. Feige and Fine~\cite{FF26} and Neogi, Pashkovich and Swamy~\cite{NPS26} use potentials based on the prices of items missing from a selected reference bundle. For a fixed bundle, maximizing the margin over prices is equivalent to a pricing problem for blocking coalitions in legislative lobbying~\cite{LSZ12}.

For agents of equal entitlements and XOS valuations, it is known that $\frac{5}{16}$-MMS allocations exist~\cite{LS26}, and the proof can be extended to show that also $\frac{5}{16}$-APS allocations exist (details omitted). For every $n \ge 2$, there are allocation instances with equal entitlements and XOS valuations for which no allocation gives every agent more than $\frac{1}{2}$-MMS~\cite{GHSY22}.

\section{Proof of the main theorem}

In this Section we provide the relevant definitions, and prove Theorem~\ref{thm:quarter}.

\subsection{Preliminaries}

The entitlements $b_i$ are positive and satisfy $\sum_{i\in\agents} b_i=1$.

For a nonnegative price function $p$ on $\items$, write $p(S)=\sum_{e\in S}p(e)$. The AnyPrice share of agent $i$ is
\[
\APS(\items,v_i,b_i)=\min_{\substack{p\geq 0\\p(\items)=1}}
\ \max_{\substack{S\subseteq\items\\p(S)\leq b_i}}v_i(S).
\]
Agents whose APS is zero can receive the empty bundle. We henceforth consider only agents with positive APS and scale their valuations so that every such agent's APS is one. Their entitlements still sum to at most one.

For a given $0 < \rho \le 1$, we wish to show existence of $\rho$-APS allocations, giving each agent $i$ an \emph{acceptable} bundle, one of value at least $\rho$. We will set $\rho=1/4$ in the proof.

An XOS valuation is the pointwise maximum of a collection of nonnegative additive valuations.
For every agent $i$ and every bundle $B$
of value at least one to her (an APS bundle),
choose an additive valuation $w$ in the XOS representation of $v_i$ that attains the maximum on $B$. Set $p_B(e)=w(\{e\})/w(B)$ for each $e\in B$. Since $w(B)=v_i(B)\geq 1$ and $w(S)\leq v_i(S)$ for every $S\subseteq B$, these weights satisfy
\[
p_B(B)=1
\qquad\text{and}\qquad
p_B(S)\leq v_i(S)\quad\text{for every }S\subseteq B.
\]
These weights will be used when setting prices on newly allocated items.

\subsection{The margin objective function}
\label{sec:marginPotential}

Consider a partial allocation $A=(A_1,\ldots,A_n)$ in which agents receive disjoint bundles and some items may remain unallocated. A nonnegative price function $p$ is \emph{permissible} for $A$ if
\begin{enumerate}
\item $p(A_i)\leq b_i$ for every agent $i$.
\item $p(e)=0$ for every unallocated item $e$.
\end{enumerate}

Given a bundle $S$ and prices $p$ on its items, the margin of agent $i$ is
\[
\mu_i(S,p)=
\min_{\substack{R\subseteq S\\v_i(S\setminus R)<\rho}}p(R).
\]
That is, the margin is the smallest price one would have to pay to remove enough items from $S$ so that the remaining bundle becomes unacceptable to $i$. If $S$ is already unacceptable, its margin is zero.

\begin{figure}[ht]
\centering
\includegraphics[width=.64\linewidth]{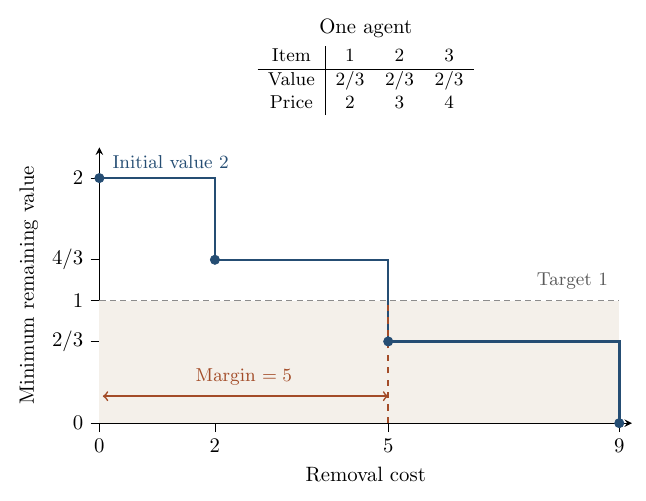}
\caption{The margin of a bundle of three goods with additive valuation. Values are displayed in units of $\rho$ and prices in units of $b_i/9$. Removal of any one good leaves the bundle acceptable. The cheapest removal that makes the bundle unacceptable consists of two goods of total price $5b_i/9$.}
\label{fig:margin}
\end{figure}

Figure~\ref{fig:margin} illustrates the effect of indivisibility on the margin. In this example, the difference $v_i(S)-\rho$ is $\rho$, but a removal that makes $S$ unacceptable must remove goods of value at least $4\rho/3$. Its price depends on the prices assigned to the goods.

We define the total margin of a partial allocation $A$ and a permissible price function $p$ to be
\[
\mu(A,p)=\sum_{i\in\agents}\mu_i(A_i,p).
\]

We maximize the total margin over the partial allocations and permissible price functions jointly. This gives the statement of Theorem~\ref{thm:quarter}.
In the statement of that theorem, a pair $(A,p)$ maximizing the total margin exists. There are finitely many partial allocations, and for each partial allocation, the set of permissible price functions is compact. The margin of each agent is the minimum of finitely many continuous linear functions of the prices, and so the total margin is continuous.

\subsection{Proof of Theorem~\ref{thm:quarter}}

Suppose for the sake of contradiction that $A_i$ is unacceptable for agent $i$ in the maximizing pair $(A,p)$. We may set the prices of all items in $A_i$ to zero, since $\mu_i(A_i,p)=0$ and the margins of the other agents are unaffected. The total price of the items is then at most $1-b_i$. By the price-based definition of the APS, there is an APS bundle $B$ for agent $i$ satisfying
\begin{equation}\label{eq:cheap}
p(B)\leq (1-b_i)b_i.
\end{equation}
Indeed, when the total price is positive we apply the definition to the normalized prices. If it is zero, any APS bundle satisfies~\eqref{eq:cheap}.

We will choose a subset $S\subseteq B$ with $p_B(S)>0$ and give $S$ to agent $i$ in place of $A_i$. For every other agent $j$, set $A'_j=A_j\setminus S$, and set $A'_i=S$. The prices of the items in $A'_j$ for $j\neq i$ remain unchanged. Each item $e\in S$ receives the new price
\begin{equation}\label{eq:newPrice}
q_S(e)=b_i\frac{p_B(e)}{p_B(S)}.
\end{equation}
Set the prices of all unallocated items to zero. The resulting price function $p'$ is permissible for $A'$, since $q_S(S)=b_i$ and the total price of any other agent's bundle does not increase.

\begin{proposition}\label{prop:margin-increase}
With the above notation,
\[
\mu(A',p')\geq \mu(A,p)-p(S)+\mu_i(S,q_S).
\]
\end{proposition}

\begin{proof}
For every agent $j\neq i$, let $D_j=A_j\cap S$ be the set of items taken from her. Let $R_j$ be a minimum-price subset of $A_j\setminus D_j$ whose removal makes that remaining bundle unacceptable to $j$. Then removal of $D_j\cup R_j$ from $A_j$ makes the bundle unacceptable to $j$, so
\[
\mu_j(A_j,p)\leq p(D_j)+p(R_j)
=p(D_j)+\mu_j(A'_j,p').
\]
Since the sets $D_j$ are disjoint, the total decrease in the margins of the other agents is at most $p(S)$. Agent $i$'s margin changes from zero to $\mu_i(S,q_S)$, which gives the proposition.
\end{proof}

It follows that it suffices to find a choice of $S$ for which
\begin{equation}\label{eq:improvement}
\mu_i(S,q_S)>p(S).
\end{equation}

{\bf Case 1.} If $B$ contains an item $e$ with $p_B(e)\geq\rho$, choose $S=\{e\}$. This item alone has value at least $\rho$ to $i$, and its new price is $b_i$. Thus $\mu_i(S,q_S)=b_i$, whereas $p(S)\leq p(B)\leq(1-b_i)b_i<b_i$. This proves~\eqref{eq:improvement}.

{\bf Case 2.} The case in which every item in $B$ has $p_B$-weight less than $\rho$ requires a choice of a larger set. Before explaining how we choose $A'_i$, we explain what difficulty this choice needs to overcome.

A natural lower bound on the margin of a nonempty choice $S$ with positive $p_B$-weight is
\[
\mu_i(S,q_S)\geq b_i\frac{p_B(S)-\rho}{p_B(S)}.
\]
At $\rho=1/4$ this estimate may fail to yield any choice satisfying~\eqref{eq:improvement}. To see why, suppose that $p(e)=b_i(1-b_i)p_B(e)$ on $B$. Writing $w=p_B(S)>0$, the difference between the lower bound and $p(S)$, divided by $b_i$, tends to
\[
1-\frac{1}{4w}-w=-\frac{(w-1/2)^2}{w}
\]
as $b_i$ tends to zero. If no subset has $p_B$-weight exactly $1/2$, this difference is strictly negative for every positive-weight subset for sufficiently small $b_i$. To overcome this last difficulty, we show if no subset of $B$ has $p_B$-weight exactly $1/2$, then we can derive stronger lower bounds on $\mu_i(S,q_S)$.

Let $B'$ be a subset of $B$ of smallest $p_B$-weight satisfying $p_B(B')\geq 1/2$. Write $B''=B\setminus B'$ and $a=p_B(B')$. Since each item has $p_B$-weight less than $1/4$, by adding items until their combined weight is at least $1/2$ we obtain a set of weight less than $3/4$. Hence
\[
\frac12\leq a<\frac34,\qquad
p_B(B'')=1-a>\frac14.
\]
Both parts are acceptable for agent $i$.

The key observation is that
\begin{equation}\label{eq:margin-sum}
\mu_i(B',p_B)+\mu_i(B'',p_B)\geq a.
\end{equation}
Indeed, let $R'$ and $R''$ be removal sets attaining these two margins, respectively. The remaining value in each part is less than $1/4$, so the remaining $p_B$-weight in each part is less than $1/4$. As a result, $p_B(R'\cup R'')>1/2$. By the choice of $B'$, the weight of this union is at least $a$, which is~\eqref{eq:margin-sum}.

We consider two choices for $S$, either $B'$ or $B''$, and price each of them separately (using ~(\ref{eq:newPrice})) so that its new price is $b_i$. Let $x=\mu_i(B'',p_B)$. By~\eqref{eq:margin-sum}, $\mu_i(B',p_B)\geq a-x$. The sum of the margins under the two possible new price functions satisfies
\begin{align*}
\mu_i(B',q_{B'})+\mu_i(B'',q_{B''})
&\geq b_i\frac{a-x}{a}+b_i\frac{x}{1-a}\\
&=b_i\left(1+\frac{x}{1-a}-\frac{x}{a}\right)\\
&\geq b_i,
\end{align*}
where the last inequality follows from $a\geq 1/2$.

On the other hand, the sum of the acquisition prices satisfies
\[
p(B')+p(B'')=p(B)\leq (1-b_i)b_i.
\]
Consequently, at least one of the two choices satisfies~\eqref{eq:improvement} (in fact, the increase in the total margin is at least $b_i^2/2$). By Proposition~\ref{prop:margin-increase}, the resulting partial allocation and permissible prices have a strictly larger total margin than $(A,p)$. This contradicts maximality.

Thus, every agent with positive APS has a bundle of value at least $1/4$ in the normalized instance. Any remaining items can be allocated arbitrarily, since the valuations are monotone. \hfill$\square$

\section{Discussion}
\label{sec:discussion}

We provide here further comparison of our Theorem~\ref{thm:quarter} and the approach initiated in~\cite{GHSY22}, that obtained $\frac{1}{5}$-MMS for agents of equal entitlements and XOS valuations. The function to maximize in~\cite{GHSY22} was the (capped) welfare function, whereas we replace it by a ``sum of margins" function, where margins are measured using item prices. This leads to two main differences.

The analysis in~\cite{GHSY22} showed that every agent $i$ can get a value of at least $\frac{1 - \delta_i}{4}$-MMS, where $\delta_i$ is the value of the item of highest value under $v_i$ (when valuations are scaled so that the MMS is~1). This required upper bounding $\delta_i$. This was done by a preliminary step that removed items of large value (together with agents willing to take them). In~\cite{GHSY22}, this led to $\delta \le \frac{1}{5}$. This preliminary step was improved in subsequent work~\cite{akrami, FG25}. However, it had two major limitations. One is that it applied only to agents with equal entitlements. The other is that it could only lead to bounds that approach $\frac{1}{4}$ from below.

Our approach of maximizing margins overcomes these two limitations. We do not require a preliminary step, because items of large value are not an obstacle to our analysis. On the contrary, they form the easier of the two cases in the proof of Theorem~\ref{thm:quarter}. Consequently, our proof applies also to agents with unequal entitlements.

Considering margins instead of welfare also helps improve the approximation ratio. To see why, observe that the contribution of an agent to the welfare  can be decomposed into two components (more accurately, the decomposition applies when value is measured as sum of prices): the margin, and the value left in the remaining bundle that is not acceptable. This second component is largely irrelevant, as local improvement steps do not distinguish between bundles that are not acceptable. Incorporating this irrelevant component into the objective function distorts the analysis.
A similar phenomenon appears in~\cite{FG26}. There, it was initially shown that there are $\rho$-MMS allocations for agents of equal entitlements and XOS valuations, where $\rho$ becomes larger than $\frac{1}{4}$ as $n$ grows. The initial proof used a welfare-based potential function, and converged to around {$\frac{11}{40}$}.
Later, replacing this by a margin-based potential function, the bounds were shown to converge to $\frac{1}{3}$ as $n$ grows.
(This modification is currently stated only in the EC 2026 proceedings version of~\cite{FG26}.)

Returning to our paper, we note that recovering the $\frac{1}{5}$ ratio of~\cite{GHSY22} is easy for margin-based function. In case~2 in the proof of Theorem~\ref{thm:quarter}, bundle $B$ can be partitioned into two bundles, each of value at least $\frac{2}{5}$. Taking as $A'_i$ the one of lower $p$-price suffices. The cleverness in the proof of case~2 is to show that $\frac{1}{4}$ is also achievable.

However, {we believe that} a ratio of $\frac{1}{4}$ is not a limit to what the margin-based objective achieves. In our proof of Theorem~\ref{thm:quarter} {we leave room for improvement}. We do not analyse global maxima of the objective function. Instead, we only consider local maxima with respect to a simple operation: an arbitrary single agent that does not hold an acceptable bundle selects a new bundle. Moreover, given the new allocation, we do not optimize the prices of the items. Specifically, if for agent $j$, her acceptable bundle $A_j$ is replaced by an acceptable bundle $A'_j \subset A_j$, we give the items of $A'_j$ the same price that they had as when the agent was holding $A_j$. However, these prices {may} now sum to less than $b_j$, so we can scale them up. Thus, with respect to prices, we do not even analyse local maxima.

It turns out (or more exactly, claimed by the AI tools that we are using) that using ideas as above, it can be shown that Theorem~\ref{thm:quarter} can be proved with a value of $\rho$ that is strictly larger than $\frac{1}{4}$.

{We do not know the largest value of $\rho$ for which Theorem~\ref{thm:quarter} holds. Here, we only present a simple example that shows that it cannot exceed $\frac{3}{7}$, not even in the special case of equal entitlements and when all agents have the same valuation function. In particular, maximizing the sum of margins cannot guarantee $\frac{1}{2}$-APS.}

{There are eight agents with equal entitlements and 56 items. The items are grouped in seven groups, each containing eight items. Each group is referred to as a color.
The common XOS valuation $v$ of all agents is the maximum of the seven color counts in a bundle. Before normalization, the APS is $7$. It is at most~7 because under uniform prices an agent can afford at most~7 items.} It is at least~7 because at prices summing to one, the seven cheapest items of a cheapest color cost at most $\frac18$.

{Suppose all eight bundles are acceptable for some $\rho>\frac37$. In each bundle mark four items of a most frequent color. Two bundles have the same marked color. As there are only eight items of this color, both bundles have value four.}

{In each of these two bundles, removing the cheapest item of each color occurring four times leaves value three and costs at most $\frac14$ of the budget. Give one of the two agents all eight items of the shared color at equal prices totaling her budget. Now five items must be removed, so the total margin increases ($\frac58>\frac14+\frac14$).}

{In this very example, a $\frac47$-APS allocation exists, simply by giving six agents one color each and splitting the remaining color equally between the other two. This gap reinforces our belief that other approaches can achieve better approximation ratios than those attainable by maximizing the sum of margins.}

\subsection*{AI disclosure}

The main results were derived primarily using OpenAI's Codex, which also assisted in preparing the manuscript. The authors subsequently clarified and simplified the proofs and take full responsibility for the contents of the paper.

\bibliographystyle{alpha}
\bibliography{aps-quarter-margins}

\end{document}